\documentclass[
reprint, 
superscriptaddress,
 amsmath,amssymb,
 aps,
prb,
superscriptaddress,
]{revtex4-2}

\usepackage{dcolumn}
\usepackage{hhline}
\usepackage{multirow}
\usepackage{graphicx}
\usepackage{hyperref}
\usepackage{color}
\usepackage{tikz}
\usepackage[compat=1.1.0]{tikz-feynhand}
\usepackage{ascmac,amsmath,amsfonts,amsthm,amssymb}
\usepackage{url}
\usepackage{siunitx}
\usepackage[whole]{bxcjkjatype}

\usepackage[english]{babel}
\makeatletter
\let\l@en\l@english
\makeatother

\usepackage{bm}

\usepackage{physics}

\usepackage{MnSymbol}

\usepackage{tikz}
\usetikzlibrary{positioning,shapes.misc}
\usepackage{tikz-feynhand}

\usepackage{hyperref}
\hypersetup{
    colorlinks=true,
    urlcolor=blue,
    citecolor=blue,
    linkcolor=blue
}

\newcommand{\n}{\nonumber \\}

\def\ket#1{|#1\rangle }

\def\braket#1{\langle #1 \rangle}
\def\n{\nonumber \\ }

\definecolor{darkgreen}{rgb}{0.0,0.45,0.0}

\tikzset{
  dot/.style={
    circle,
    fill=black,
    minimum size=3pt,
    inner sep=0pt
  }
}

\begin{document}


\title{Inverse Faraday and inverse Cotton-Mouton effects in nonrelativistic magnets:\\Spin and orbital responses with spin point group analysis}

\author{Kosuke Tazuke}
\altaffiliation[kosuketazuke@g.ecc.u-tokyo.ac.jp]{}
\affiliation{Department of Applied Physics, The University of Tokyo, Hongo, Tokyo, 113-8656, Japan}
\affiliation{Department of Physics, Kyoto University, Kyoto, 606-8502, Japan}

\author{Takahiro Morimoto}
\affiliation{Department of Physics, Kyoto University, Kyoto, 606-8502, Japan}

\author{Koki Shinada}
\affiliation{RIKEN Center for Emergent Matter Science (CEMS), Wako, Saitama 351-0198, Japan}

\begin{abstract}
    We theoretically investigate light-induced magnetization phenomena through the inverse Faraday and inverse Cotton–Mouton effects in magnetically ordered systems.
    We develop a second-order response formalism incorporating spin, atomic orbital, and itinerant orbital contributions.
    We consider systems with orbital magnetic order or collinear, coplanar, and noncoplanar spin magnetic order as magnetically ordered systems and use spin point groups to establish the selection rules for their spin and orbital responses in the nonrelativistic limit. 
    This symmetry analysis reveals that the spin and orbital responses allowed in the absence of spin–orbit coupling (SOC) differ among the four types of magnetic order.
    In addition, we numerically investigate the frequency dependence and relative magnitudes of the spin and orbital responses using microscopic models for each type of magnetic order. 
    We find that the orbital response is larger than or comparable to the spin response in many of the cases exhibiting sizable responses without SOC.
    In particular, orbital magnetic order yields a dominant orbital response, coplanar spin magnetic order favors a dominant spin response, and noncoplanar spin magnetic order produces spin and orbital responses of comparable magnitude in the nonrelativistic limit.
    These findings identify magnetic order as a key factor in controlling the balance between spin and orbital contributions and suggest opportunities for efficient optical control of magnetization through orbital degrees of freedom.
\end{abstract}

\date{\today}

\maketitle

\section{Introduction}

\begin{figure}[t]
    \centering
    \includegraphics[width = \linewidth]{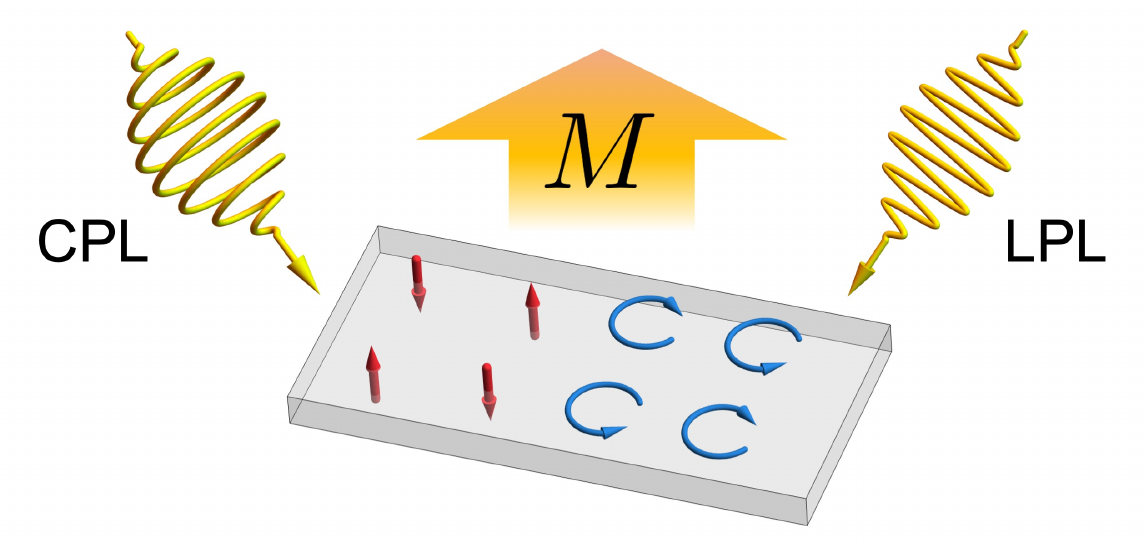}
    \caption{ 
    Schematic picture of the inverse Faraday and inverse Cotton-Mouton effects in magnetically ordered systems. The static magnetization is induced by illumination of circularly polarized light (CPL) and linearly polarized light (LPL). The material has a magnetic order such as spin order and orbital order. The red and blue arrows represent the spin and orbital magnetic orders in the material, respectively.
    }
    \label{fig: schematic}
\end{figure}

Magnetism is one of the most fundamental properties of solids and plays a central role in determining their electronic, optical, and transport properties. The microscopic origin of magnetic order is mainly classified into two types: spin magnetic order and orbital magnetic order~\cite{Aryasetiawan2019-ma}.
Spin magnetic order in solids can be classified as collinear, coplanar, or noncoplanar according to the spatial arrangement of the spins. 
These differences in spin configuration are directly reflected in the electronic states and transport phenomena of materials~\cite{Smejkal2022-qo,Tokura2017-mq}.
For example, collinear altermagnets exhibit momentum-dependent spin splitting despite having no net magnetization, even in the absence of relativistic spin-orbit coupling (SOC)~\cite{Smejkal2022-ci,Smejkal2022-qa}. Another example is the topological Hall effect in noncoplanar magnets, where the scalar spin chirality acts as a fictitious magnetic field affecting the orbital motion of conduction electrons~\cite{Ohgushi2000-ia,Takagi2023-kv}. These examples demonstrate that the spatial arrangement of spins can significantly influence not only the spin states of conduction electrons but also their orbital motion, even in the absence of SOC.
Such nonrelativistic phenomena are particularly attractive for spintronic applications, as they can give rise to sizable physical responses without requiring strong SOC, thereby broadening the range of candidate materials. 
Interest in these phenomena in magnets has led to the increasing use of spin space groups~\cite{Liu2022-uh,Chen2024-zi,Jiang2024-ri,Xiao2024-vb,Schiff2025-eg}. While magnetic space groups have been widely used to analyze the symmetry of magnetic systems, spin point and space groups, which treat spin-space and spatial symmetries independently, provide a framework for symmetry analysis in the absence of SOC. 

While spin magnetic order is realized in many magnetic materials, orbital magnetization arising from the orbital motion of electrons provides another important source of magnetism in solids. 
Recent experimental studies of two-dimensional materials suggest that the orbital magnetic order is realized by spontaneous breaking of time-reversal symmetry such as orbital ferromagnetic order in graphene-based heterostructures~\cite{Tschirhart2021-yn,Grover2022-py,Han2023-fs} and loop current order in kagome metals and superconductors~\cite{Jiang2021-kb,Mielke2022-sn}. These experimental findings open up new opportunities for orbitronics, which aims to exploit the orbital degrees of freedom of electrons for information storage and processing~\cite{Go2021-qr,Cysne2025-ib,Ando2025-so,Yesudas2026-qo}.

The inverse Faraday and inverse Cotton–Mouton effects are magneto-optical phenomena in which circularly and linearly polarized light, respectively, induce a static magnetization, as illustrated in Fig.~\ref{fig: schematic}. These effects enable ultrafast control of magnetism in solids without an external magnetic field and have been extensively studied both theoretically~\cite{Pitaevskii1961-em,Pershan1966-lk,Hertel2006-kw,Taguchi2011-du,Takayoshi2014-oa,Takayoshi2014-gf,Battiato2014-ps,Berritta2016-je,Tanaka2020-ul,Gao2020-ki,Tokman2020-bm,Xu2021-ha,Liang2021-cv,Dannegger2021-qy,Mishra2023-je,Sharma2024-dx,Tanaka2024-yi,Adamantopoulos2024-oi,Watanabe2024-re,Cao2024-vq,Mishra2025-xv,Tazuke2025-nk,Cardoso2026-qm,Syljuasen2026-he,Lin2026-qf,Yoshida2026-wd,Kanda2025-kw,Kanda2026-yb,Kirikoshi2026-xv,Mishra2026-ew} and experimentally~\cite{van-der-Ziel1965-vj,Satoh2010-da,Ben-Amar-Baranga2011-xr,Makino2012-yy,Tzschaschel2017-ap,Kawaguchi2020-pk,Amano2022-tt,Ortiz2023-xv}. 
Although theoretical studies have often focused on the induced spin magnetization, the orbital contribution has recently attracted increasing attention through both theoretical calculations and experimental measurements, highlighting the importance of orbital magnetization in the optical response as well as transport phenomena~\cite{Xu2021-ha,Sharma2024-dx,Cao2024-vq,Tazuke2025-nk,Cardoso2026-qm,Syljuasen2026-he,Lin2026-qf,Yoshida2026-wd,Kirikoshi2026-xv}. These studies have also explored magnetically ordered systems, including first-principles calculations of light-induced spin and orbital magnetization in collinear altermagnets~\cite{Adamantopoulos2024-oi} and experimental demonstrations of optical control of orbital magnetism in magic-angle twisted bilayer graphene~\cite{Persky2026-jk}.

Despite growing interest in nonrelativistic phenomena in magnets, orbital magnetic order, and optically induced orbital magnetization, the influence of magnetic order on light-induced spin and orbital magnetization remains not fully understood. Magnetic order can modify both the characteristics and magnitudes of these responses, offering potential routes to more efficient optical switching of magnetization. Orbital magnetic order directly modifies the orbital electronic structure, whereas spin magnetic order can influence orbital motion through the spatial arrangement of the spin moments. These mechanisms suggest that the relative importance of spin and orbital contributions depends strongly on the nature of magnetic order and the possibility of the enhancement of the response in the nonrelativistic limit. However, a systematic comparison of the magnitudes of spin and orbital responses, together with a spin-group analysis of their selection rules, remains lacking across different types of magnetic order in the inverse Faraday and inverse Cotton–Mouton effects. It therefore remains unclear which contribution dominates and whether SOC is required. Addressing these questions will clarify how magnetic order governs light-induced magnetization and guide the design of enhanced responses for optical control of magnetism.

In this paper, we theoretically investigate the effect of magnetic order in the inverse Faraday and Cotton-Mouton effect. 
We formulate the second-order response tensor for the inverse Faraday and inverse Cotton-Mouton effect including the spin, atomic orbital, and itinerant orbital contributions. 
We examine its transformation properties under time reversal and characterize its low-frequency divergences in topological semimetals with gapless dispersions. We then introduce five setups: systems without magnetic order, with orbital magnetic order, and with collinear, coplanar, or noncoplanar spin magnetic order. For each setup, we specify the light polarization corresponding to the inverse Faraday or inverse Cotton–Mouton effect and use spin point groups to determine whether the spin and orbital responses are allowed in the absence of SOC. Then, using concrete models for these setups, we numerically evaluate the frequency dependence and magnitudes of the responses, identify the dominant contribution, and investigate how the response characteristics depend on magnetic order. 
These analyses demonstrate that the selection rules for spin and orbital responses depend on the type of magnetic order, leading to contrasting response characteristics across the different setups. In the weak SOC regime, the orbital contribution dominates in systems without magnetic order or with orbital magnetic order, whereas the spin contribution dominates in systems with coplanar spin order. In systems with noncoplanar spin order, the two contributions become comparable in magnitude.

The remainder of this paper is organized as follows. In Sec.~\ref{sec : formulation}, we present the second-order response tensor for the inverse Faraday and Cotton-Mouton effects and provide time reversal symmetry and scaling analysis of the response tensor. Sec.~\ref{sec: setup and spin group analysis} begins with introducing the systems and corresponding setups for analysis, followed by a symmetry analysis of the response tensor based on the spin point group. In Sec.~\ref{sec: result}, we introduce the models for each setup and show the numerical results of the response tensor. Finally, we provide disucssion in Sec.~\ref{sec: discussion and summary}.

\section{Formulation}\label{sec : formulation}

In this section, we formulate the magnetization response of the inverse Faraday and inverse Cotton-Mouton effects by employing the standard perturbation theory to derive the second-order response tensor. We also present symmetry and scaling analyses of the response tensor to determine its time-reversal parity and low-frequency behavior in topological semimetals.

\subsection{Second order response tensor}

We consider the quadratic nonlinear response of the orbital magnetization to the electric field of light, analogous to the analysis of the photocurrent response~\cite{Parker2019-nw,Ahn2020-vo,Watanabe2021-ut}. The nonlinear response tensor is given as
\begin{align}
    M^{\mu}_{\text{tot}}(\Omega) =
    \sum_{\alpha,\beta}
    \int &
    \frac{d\Omega_1 d\Omega_2}{(2\pi)^2}
    2\pi \delta(\Omega-\Omega_1-\Omega_2) \n
    &\times 
    \zeta^{\mu\alpha\beta}(\Omega;\Omega_1,\Omega_2)
    E^{\alpha}(\Omega_1)E^{\beta}(\Omega_2)
\end{align}
where $M_{\text{tot}}$ is the total magnetization including both spin and orbital contributions, $E$ is the electric field, and $\Omega,\Omega_1,\Omega_2$ corresponds to the frequencies of the response or the input fields.

In the following, we focus on the DC response, namely, $\Omega=0$ and we consider the monochromatic light with the frequency $\omega$. Then, the DC response of the orbital magnetization can be transformed as
\begin{align}
    M^{\mu}_{\text{tot}}(\Omega = 0) 
    =& \sum_{\alpha,\beta}\zeta^{\mu\alpha\beta}(0;\omega,-\omega)E^{\alpha}(\omega)E^{\beta}(-\omega) \n
    &+ \sum_{\alpha,\beta}\zeta^{\mu\alpha\beta}(0;-\omega,\omega)E^{\alpha}(-\omega)E^{\beta}(\omega) \\
    =& \sum_{\alpha,\beta}
    \zeta^{\mu\alpha\beta}_{\text{dc}}(\omega)
    E^{\alpha}(\omega)E^{\beta}(-\omega). \label{eq: dc response} 
\end{align}
Here, we introduce the following tensor for the DC response 
\begin{align}
    \zeta^{\mu\alpha\beta}_{\text{dc}}(\omega)
    &\equiv
    \zeta^{\mu\alpha\beta}(0;\omega,-\omega)
    +
    \zeta^{\mu\beta\alpha}(0;-\omega,\omega),
\end{align}
and analyzing this tensor is the main focus in the following.
Hereafter, we omit the frequency labels from the tensor notation for simplicity.

One can decompose $\zeta^{\mu\alpha\beta}_{\text{dc}}$ into the real and imaginary parts as
\begin{align}
    \zeta^{\mu\alpha\beta}_{\text{dc}}
    &= 
    \operatorname{Re}\zeta^{\mu\alpha\beta}_{\text{dc}}
    +
    i\operatorname{Im}\zeta^{\mu\alpha\beta}_{\text{dc}}.
\end{align}
Using Eq. (\ref{eq: dc response}) and $E(-\omega) = E^{*}(\omega)$, the real part $\operatorname{Re}\zeta^{\mu\alpha\beta}_{\text{dc}}$ is symmetric in $\alpha$ and $\beta$, corresponding to the response to linearly polarized light and the imaginary part $\operatorname{Im}\zeta^{\mu\alpha\beta}_{\text{dc}}$ is antisymmetric in $\alpha$ and $\beta$, corresponding to the response to circularly polarized light. 
In the present case of magnetization response, $\operatorname{Re}\zeta^{\mu\alpha\beta}_{\text{dc}}$ corresponds to the inverse Cotton-Mouton effect, and $\operatorname{Im}\zeta^{\mu\alpha\beta}_{\text{dc}}$ corresponds to the inverse Faraday effect.

Here, we consider the standard perturbation theory to calculate $\zeta^{\mu\alpha\beta}_{\text{dc}}$.
The noninteracting Hamiltonian is given by
\begin{align}
    H_0 &= \int_{\bm{k}}\sum_{a}\epsilon_{a\bm{k}}c^{\dagger}_{\bm{k}a}c_{\bm{k}a},
\end{align}
where $\int_{\bm{k}} = \int d^d\bm{k}/(2\pi)^d$ is the integral over the Brillouin zone, $c^{\dagger}_{\bm{k}a}$ ($c_{\bm{k}a}$) is the creation (annihilation) operator of an electron in the Bloch state with momentum $\bm{k}$ and band index $a$.
$\epsilon_{a\bm{k}}$ is the energy of the Bloch state which is given by the eigenvalue equation
\begin{align}
    H_{\bm{k}}\ket{u_{a\bm{k}}} = \epsilon_{a\bm{k}}\ket{u_{a\bm{k}}},
\end{align}
where $H_{\bm{k}}$ is the Bloch Hamiltonian and $\ket{u_{a\bm{k}}}$ is the periodic part of the Bloch wave function. The electromagnetic field is introduced through the Peierls substitution $\bm{k} \rightarrow \bm{k} + e\bm{A}(t)/\hbar$ where $-e$ is an electric charge (i.e. $e>0$) and $\bm{A}(t)$ is the vector potential. The electric field is related to the vector potential as $\bm{E}(t) = -\partial_t \bm{A}(t)$ and we neglect the magnetic field of light in the present work since the effect of magnetic field is small compared with the electric field~\cite{Tazuke2025-nk}.

Considering only the resonant contribution, under which condition the optical response is enhanced, $\zeta^{\mu\alpha\beta}_{\text{dc}}$ can be expressed as the sum of two contributions depending on the relaxation time $\tau$:
\begin{widetext}
\begin{align}
    &\zeta^{\mu\alpha\beta}_{\text{dc}}
    = 
    \zeta^{\mu\alpha\beta}_{\text{shift}}
    +
    \zeta^{\mu\alpha\beta}_{\text{inj}},
    \\
    &\zeta^{\mu\alpha\beta}_{\text{shift}}
    = 
    -i\pi e^2 \hbar^2
    \int_{\bm{k}}
    \sum_{a\neq b}
    \left\{
    \left(
    \sum_{c \neq a}
    \frac{O^{\mu}_{ac\bm{k}}v^{\beta}_{cb\bm{k}}v^{\alpha}_{ba\bm{k}}-O^{\mu}_{ca\bm{k}}v^{\beta}_{ab\bm{k}}v^{\alpha}_{bc\bm{k}}}{\epsilon_{ac\bm{k}}}
    \right)
    -
    \left(
	a,\alpha \leftrightarrow b,\beta
    \right)
    \right\}
    \frac{f_{ab\bm{k}}}{\epsilon_{ab\bm{k}}^2}
    \delta(\epsilon_{ab\bm{k}} + \hbar\omega),
    \label{eq: shift component}
    \\
    &\zeta^{\mu\alpha\beta}_{\text{inj}}
    = 
    -\pi e^2 \hbar \tau
    \int_{\bm{k}}
    \sum_{a\neq b}
    (O^{\mu}_{aa\bm{k}} - O^{\mu}_{bb\bm{k}})
	v^{\beta}_{ab\bm{k}}v^{\alpha}_{ba\bm{k}}
    \frac{f_{ab\bm{k}}}{\epsilon_{ab\bm{k}}^2}
    \delta(\epsilon_{ab\bm{k}} + \hbar\omega),
    \label{eq: injection component}
\end{align}
\end{widetext}
where $\epsilon_{ab\bm{k}} = \epsilon_{a\bm{k}} - \epsilon_{b\bm{k}}$ is the energy difference between the bands $a$ and $b$, $f_{ab\bm{k}} = f_{a\bm{k}} - f_{b\bm{k}}$ is the difference in the Fermi-Dirac distribution between the bands $a$ and $b$, $v^{\alpha}_{ab\bm{k}} = \hbar^{-1}\braket{u_{a\bm{k}}|\partial_{\alpha}H_{\bm{k}}|u_{b\bm{k}}}$ is the velocity operator with $\partial_{\alpha} = \partial/\partial k_{\alpha}$.
$O^{\mu}_{ab\bm{k}} = \braket{u_{a\bm{k}}|O^{\mu}|u_{b\bm{k}}}$ corresponds to the matrix element of the magnetization operator.

There are two contributions to the response tensor depending on the relaxation time $\tau$.
Eq.~(\ref{eq: shift component}) is independent of $\tau$, while Eq.~(\ref{eq: injection component}) is proportional to $\tau$. In analogous to the photovoltaic effect, we call the zeroth and first-order contributions in the relaxation time $\tau$ the shift component and injection component and denote them as $\zeta^{\mu\alpha\beta}_{\text{shift}}$ and $\zeta^{\mu\alpha\beta}_{\text{inj}}$, respectively.
In the present study, we focus on the response that dominates in the clean limit, $\tau\rightarrow\infty$. We therefore focus on the injection component, which is expected to dominate in the clean limit.

\begin{table*}[t]
    \caption{
    Symmetry analysis classifying the four types of response tensor components arising from linearly polarized light (LPL) or circularly polarized light (CPL), and from injection or shift components. The second line indicates the parity of the response tensor under time-reversal operation, and the third and fourth lines show the low-frequency divergence of the response tensor in $d$-dimensional systems for spin, atomic, and itinerant contributions. The divergence is characterized by the relaxation time $\tau$ and the frequency $\omega$ of the incident light.
  }
\begin{tabular}{c|c|cc|cc}
\hline
\multicolumn{2}{c|}{Response}
& LPL Injection & CPL Injection & LPL Shift & CPL Shift \\
\hhline{==|==|==}
\multicolumn{2}{c|}{Parity under $T$}
& $T$-odd & $T$-even & $T$-even & $T$-odd \\
\hline
\multirow{2}{*}{Divergence}
& Spin, atomic
& \multicolumn{2}{c|}{$O(\tau \omega^{d-3})$}
& \multicolumn{2}{c}{$O(\omega^{d-4})$} \\
& Itinerant
& \multicolumn{2}{c|}{$O(\tau \omega^{d-4})$}
& \multicolumn{2}{c}{$O(\omega^{d-5})$} \\
\hline
\end{tabular}
\label{tab:symmetry analysis}
\end{table*}

To evaluate the magnetization $O^{\mu}$ in the tight-binding model, we consider the spin and atomic orbital contributions associated with the angular momentum operators $S^\mu$ and $L^\mu$, respectively.
We additionally include the itinerant orbital contribution, $M^\mu$, which is known for the modern theory of orbital magnetization~\cite{Xiao2005-vv,Ceresoli2006-pu,Xiao2006-aw,Shi2007-kb,Resta2010-ns,Xiao2010-gy}. 
When the tight-binding system contains only $s$ orbitals, the atomic orbital contribution vanishes, and the orbital response arises entirely from this itinerant orbital contribution.
In the present formulation, this contribution is not expressed in terms of a magnetization operator; instead, it is incorporated through the band-diagonal orbital magnetic moment,
\begin{align}
    M^{\mu}_{aa} &= -\frac{e}{2\hbar}
    \epsilon_{\mu\nu\lambda}
    \text{Im}
    \braket{\partial_{\nu} u_{a\bm{k}}|\epsilon_{a\bm{k}} - H_{\bm{k}}|\partial_{\lambda} u_{a\bm{k}}}.
    \label{eq: itinerant orbital magnetization}
\end{align}
Equation~(\ref{eq: itinerant orbital magnetization}) is known as the self rotation of the Bloch wave packet in the semiclassical theory~\cite{Chang1996-cf,Sundaram1999-kp}. 
The total magnetization is given by the sum of the three contributions:
\begin{align}
    O^{\mu} = -\frac{\mu_B}{\hbar}
    \left(
        2S^{\mu} + L^{\mu}
    \right)
    + M^{\mu},
\end{align}
where $\mu_B$ is the Bohr magneton. 

\subsection{Time reversal symmetry and scaling analysis}

We first discuss the parity of the response tensor under time reversal. The periodic part of the Bloch wave function transforms under time reversal $\mathcal{T}$ as
\begin{align}
    \ket{u'_{a\bm{k}}} = \mathcal{T}\ket{u_{a-\bm{k}}}.
\end{align}
It then follows that the energy $\epsilon_{a\bm{k}}$, velocity operator $v^{\alpha}_{ab\bm{k}}$, and magnetization operator $O^{\mu}_{ab\bm{k}}$ transform under time reversal as
\begin{align}
    \epsilon'_{a\bm{k}} &= \epsilon_{a-\bm{k}}, \\
    v^{'\alpha}_{ab\bm{k}}  &= -v^{\alpha}_{ba-\bm{k}} 
    = -(v^{\alpha}_{ab-\bm{k}})^{*}, \\
    O^{'\mu}_{ab\bm{k}}  &= -O^{\mu}_{ba-\bm{k}}
    = -(O^{\mu}_{ab-\bm{k}})^{*}.
\end{align}
Using these transformation properties, we obtain the transformation of the response tensor under time reversal for the shift and injection components with linearly and circularly polarized light. The results are summarized in Table~\ref{tab:symmetry analysis}.

We note that the second-order magnetization response follows the same transformation law under time reversal as the photovoltaic response, since both magnetization and electric current are odd under time reversal. 
Their transformation laws under spatial inversion, however, differ: electric current is inversion-odd, whereas magnetization is inversion-even. Thus, unlike the photovoltaic response, the second-order magnetization response is allowed even in inversion-symmetric systems.

Next, we examine the low-frequency behavior of the magnetization response
in topological semimetals by employing scaling analysis.
Topological semimetals, such as Weyl and Dirac semimetals, can exhibit
divergent nonlinear optical responses at low frequencies, reflecting
their gapless electronic structure~\cite{Ahn2020-vo,Cao2024-vq}.
To investigate this behavior, we consider the scaling transformation
$\bm{k}\rightarrow\lambda\bm{k}$ and $\omega\rightarrow\lambda\omega$,
where $\lambda>0$ is a scaling factor and $\bm{k}$ is measured from
a band-touching point.
When the system has a linear dispersion, the Hamiltonian and its eigenvalues transform as $H_{\lambda\bm{k}} = \lambda H_{\bm{k}}$ and $\epsilon_{a\lambda\bm{k}} = \lambda \epsilon_{a\bm{k}}$, $H_{\lambda\bm{k}}=\lambda H_{\bm{k}}$ and
$\epsilon_{a\lambda\bm{k}}=\lambda\epsilon_{a\bm{k}}$,
while the periodic parts of the Bloch wave functions can be chosen
to satisfy $\ket{u_{a\lambda\bm{k}}}=\ket{u_{a\bm{k}}}$.
Applying these relations to the response tensor yields the low-frequency
scaling laws summarized in Table~\ref{tab:symmetry analysis}.
The scaling laws for the spin and itinerant orbital injection
contributions were derived in Ref.~\cite{Cao2024-vq}.
In $d$ spatial dimensions, the spin and atomic orbital injection
contributions scale as $O(\tau\omega^{d-3})$, whereas the itinerant orbital
contribution scales as $O(\tau\omega^{d-4})$.
For the shift component, the corresponding scalings are
$O(\omega^{d-4})$ and $O(\omega^{d-5})$, respectively.
Notably, the itinerant orbital contribution exhibits a more singular low-frequency behavior than the spin and atomic orbital contributions, which indicate that the itinerant orbital contribution can dominate the magnetization response in topological semimetals at low frequencies, especially in three dimensional systems.

\section{Setup and spin group analysis}\label{sec: setup and spin group analysis}

\begin{table*}[t]
\centering
\caption{
    Setup and symmetry analysis of the response tensor in spin-orbit coupling (SOC) free systems. The first column shows the five setups considered in this study. The second column indicates the light helicity for each setup. The third column shows the parity of the response tensor of the injection component under time-reversal operation. The fourth and fifth columns indicate whether the spin and orbital magnetization responses are allowed in SOC free systems, respectively.   
}
\begin{tabular}{c|c|c|c|c}
\hline
\multirow{2}{*}{Magnetic order}
& \multirow{2}{*}{Light helicity}
& \multirow{2}{*}{Tensor components}
& \multicolumn{2}{c}{SOC free systems} \\
\cline{4-5}
& & & Spin response & Orbital response \\
\hhline{=|=|=|=|=}
No magnetic order                  & CPL & $T$-even & - & $\checkmark$     \\
Orbital magnetic order             & LPL & $T$-odd  & - & $\checkmark$     \\
Spin magnetic order (collinear)     & LPL & $T$-odd  & - & - \\
Spin magnetic order (coplanar)      & LPL & $T$-odd  & $\checkmark$ & - \\
Spin magnetic order (noncoplanar)   & LPL & $T$-odd  & $\checkmark$ & $\checkmark$ \\
\hline
\end{tabular}
\label{tab:setup and spin group analysis}
\end{table*}

\begin{figure*}[t]
    \centering
    \includegraphics[width = \linewidth]{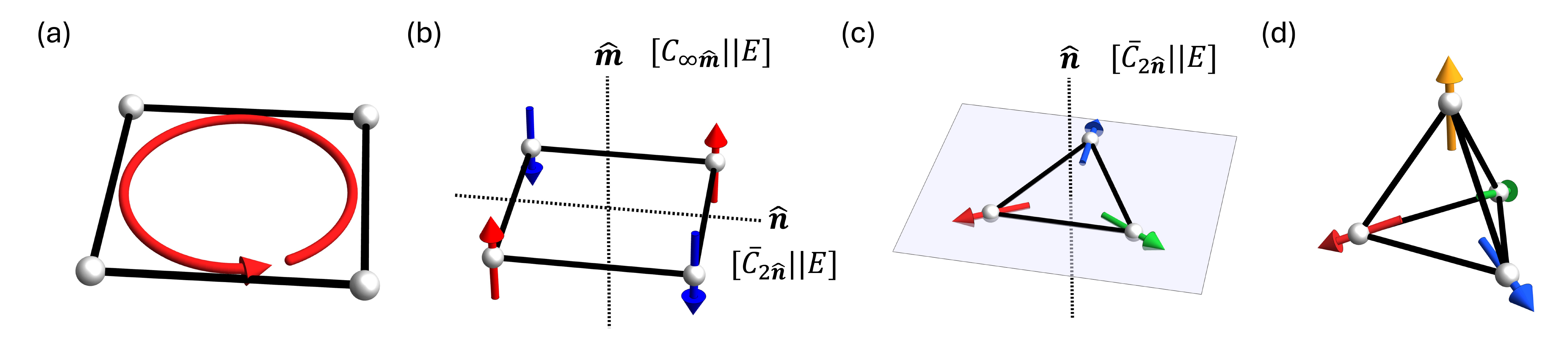}
    \caption{ 
    Schematic illustrations of (a) orbital magnetic order and (b) collinear, (c) coplanar, and (d) noncoplanar spin magnetic order. The red arrow in (a) represents a circulating current that induces the orbital magnetization. The arrows in (b), (c), and (d) represent the spin moments. Dashed lines in (b) and (c) indicate the axes parallel and perpendicular to the spin moments. The shaded plane in (c) indicates the plane in which all spin moments lie. The corresponding spin point groups are indicated in (b) and (c).}  
    \label{fig: magnetic order}
\end{figure*}

In this section, we briefly introduce the systems considered in this work and provide the symmetry analysis of the response tensor in the non-relativistic limit using spin point groups, which are subsets of spin space groups.

\subsection{Setup}

To examine the role of spin and orbital magnetic order in the inverse Faraday and Cotton–Mouton effects, we consider systems without magnetic order, with orbital magnetic order, and with spin magnetic order (Table~\ref{tab:setup and spin group analysis} and Fig.~\ref{fig: magnetic order}). For the system with spin magnetic order, we distinguish three types of configurations: collinear configurations, in which all spin moments are parallel or antiparallel to a common axis; coplanar configurations, in which the spin moments lie in a common plane but are not collinear; and noncoplanar configurations, in which no single plane contains all spin moments.

For the system with no magnetic order, which preserves time-reversal symmetry, we consider the response to circularly polarized light, namely, the inverse Faraday effect. The corresponding response of the injection component is $T$-even and is therefore allowed by time-reversal symmetry. In contrast, the injection component when considering linearly polarized light is $T$-odd and vanishes in a time-reversal-symmetric system. For systems with spin or orbital magnetic order, we consider the response to linearly polarized light, namely, the inverse Cotton–Mouton effect.
Since this injection contribution is $T$-odd and vanishes in the absence of magnetic order, it is suitable for investigating the role of magnetic order in the response. The five setups described above are summarized in Table~\ref{tab:setup and spin group analysis}.

\subsection{Spin point group analysis}\label{sec: spin point group analysis}

Whether relativistic SOC is required for spin and orbital responses depends on the presence and type of magnetic order. In systems with SOC, spin and spatial operations are coupled, and the symmetry is analyzed using magnetic point groups, which combine spatial operations with time reversal. In contrast, in the absence of SOC, spin and spatial operations decouple, and spin point groups, which treat spin rotations independently of spatial operations, provide the appropriate framework for analyzing symmetry properties in the nonrelativistic limit~\cite{Liu2022-uh,Chen2024-zi,Jiang2024-ri,Xiao2024-vb,Schiff2025-eg}. The spin point group analysis offers two key advantages: it determines whether a response is allowed or forbidden in the non-relativistic limit and clarifies the distinct selection rules for spin and orbital response~\cite{Watanabe2024-sn}.
For the five cases described above, we consequently use spin point groups to determine whether spin and orbital responses are allowed or forbidden in the non-relativistic limit.

Before discussing the spin point group analysis for each setup, we introduce the notation and describe how the response tensor transforms under spin point group operations.
An element of a spin point group is denoted by $[S\Vert R]$, where $S\in O(3)$ describes the transformation of spin vectors and $R\in O(3)$ is a spatial point-group operation. The determinant of $S$ specifies whether the full symmetry operation is unitary ($\det S=+1$) or antiunitary ($\det S=-1$). In the latter case, the operation includes time reversal, which acts on both the spin and orbital degrees of freedom, although its presence is indicated by $S$ in this notation.
The transformation of the response tensor depends on both its time-reversal parity and whether it describes spin or orbital magnetization response. For the spin response, the magnetization index $\mu$ transforms under the spin-space operation $S$, whereas for the orbital response, it transforms under the spatial operation $R$. In both cases, the electric-field indices $\alpha$ and $\beta$ transform under $R$. Including the determinant factors associated with the axial-vector character of magnetization and the time-reversal parity of the response tensor, the symmetry constraints are given by~\cite{Etxebarria2025-zt,Zuo2026-zw} 
\begin{align}
    \zeta^{\mu\alpha\beta}_{\text{even,spin}} &=
    \det(S)S^{\mu\mu'}R^{\alpha\alpha'}R^{\beta\beta'}
    \zeta^{\mu'\alpha'\beta'}_{\text{even,spin}}, \\
    \zeta^{\mu\alpha\beta}_{\text{odd,spin}} &=
    S^{\mu\mu'}R^{\alpha\alpha'}R^{\beta\beta'}
    \zeta^{\mu'\alpha'\beta'}_{\text{odd,spin}}, \\
    \zeta^{\mu\alpha\beta}_{\text{even,orbital}} &=
    \det(R)R^{\mu\mu'}R^{\alpha\alpha'}R^{\beta\beta'}
    \zeta^{\mu'\alpha'\beta'}_{\text{even,orbital}}, \\
    \zeta^{\mu\alpha\beta}_{\text{odd,orbital}} &=
    \det(S)\det(R)R^{\mu\mu'}R^{\alpha\alpha'}R^{\beta\beta'}
    \zeta^{\mu'\alpha'\beta'}_{\text{odd,orbital}},
\end{align}
where the subscripts \textit{even} and \textit{odd} denote the time-reversal-even and time-reversal-odd components of the response tensor, respectively, and \textit{spin} and \textit{orbital} denote the spin and orbital responses.

Next, we analyze the symmetry constraints for each setup using spin point groups in the non-relativistic limit. Both system with no magnetic order and those with purely orbital order possess an $SO(3)$ spin-rotation symmetry, allowing arbitrary rotations in spin space. This symmetry forbids all components of the spin response in the absence of SOC.

For any collinear or coplanar spin configuration, a unit vector $\hat{\bm{n}}$ can be chosen perpendicular to all spin moments. In collinear magnets, it can point in any direction within the plane perpendicular to the common spin axis. In coplanar magnets, it is perpendicular to the plane containing all spin moments.
The system is invariant under $[\bar C_{2\hat{\bm n}}\Vert E]$ (Fig.~\ref{fig: magnetic order}(b,c)), where $\bar C_{2\hat{\bm n}}$ denotes spin inversion combined with a $\pi$ rotation about such unit vector $\hat{\bm n}$, and $E$ is the identity operation in real space. Its action on spin vectors is a reflection across the plane perpendicular to $\hat{\bm n}$, while the full operation combines a spin rotation with time reversal acting on both spin and orbital degrees of freedom. This symmetry forbids all components of the $T$-odd orbital response, $\zeta^{\mu\alpha\beta}_{\mathrm{odd,orbital}}$, as well as the component of the $T$-odd spin response along $\hat{\bm n}$, $\zeta^{\hat{\bm n}\alpha\beta}_{\mathrm{odd,spin}}$, namely the magnetic responses perpendicular to the spin moment are forbidden.

Collinear magnets additionally possess continuous spin-rotation symmetry about the common spin axis $\hat{\bm m}$, denoted by $[C_{\infty\hat{\bm m}}\Vert E]$, which is depicted in Fig.~\ref{fig: magnetic order}(b). This symmetry restricts the spin response to the component parallel to $\hat{\bm m}$, forbidding all transverse components irrespective of their time-reversal parity. 
The longitudinal spin response, \(\zeta^{\hat{\bm m}\alpha\beta}_{\mathrm{spin}}\), is not forbidden by these spin point group symmetries. However, the uniform longitudinal spin response of itinerant electrons vanishes due to spin conservation: the total spin component along \(\hat{\bm m}\) commutes with both the unperturbed Hamiltonian and the spin-independent light–matter coupling and therefore remains unchanged during the driven dynamics.

Noncoplanar spin configurations generally lack these spin-only symmetries, thereby reducing the spin-only group to the trivial group. Thus, not only spin but also orbital responses can be finite even in the absence of SOC, although additional symmetries may still constrain individual tensor components.

These symmetry constraints are summarized in Table~\ref{tab:setup and spin group analysis}. 
Notably, this analysis reveals distinct SOC dependences of the spin and orbital responses across the four setups for magnetically ordered systems. For sufficiently weak SOC, the orbital response is expected to dominate in systems without magnetic order and with orbital magnetic order, whereas the spin response is expected to dominate in coplanar magnets. The spin magnetic order is therefore necessary for the spin contribution to dominate in the weak SOC regime. In addition, among the spin-ordered setups, an orbital response without SOC is allowed only for noncoplanar order.

While these constraints identify which responses can survive without SOC, they do not, however, determine the relative magnitudes of the allowed responses. In particular, it remains unclear how orbital magnetic order affects the magnitude of the orbital response and whether spin or orbital contributions dominate in collinear and noncoplanar magnets. To address these questions, we introduce concrete models realizing the five setups and numerically evaluate their responses in the next section.

\begin{figure*}[t]
    \centering
    \includegraphics[width = \linewidth]{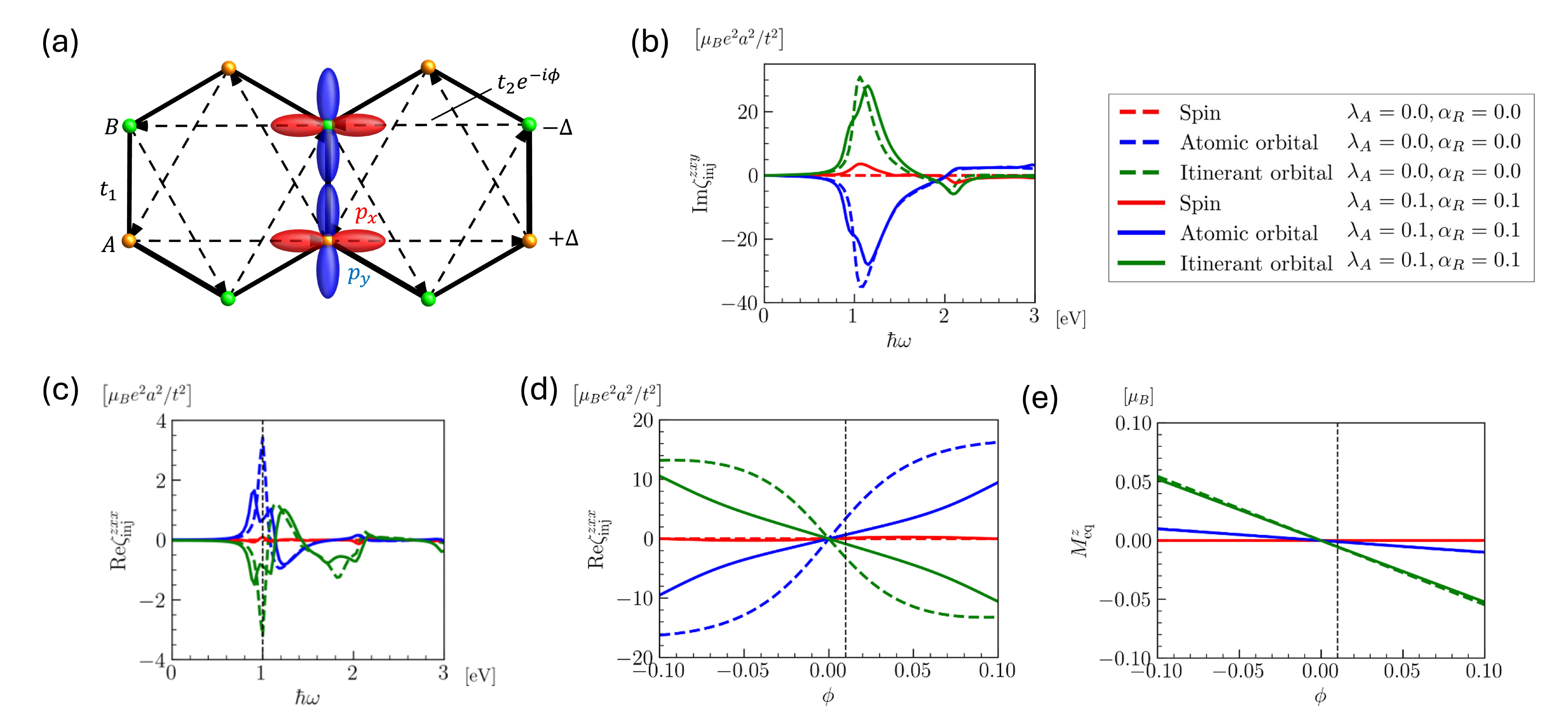}
    \caption{ 
        Schematic and numerical results for systems with no magnetic order and orbital magnetic order. (a) Schematic illustration of a honeycomb lattice with $p_x$ and $p_y$ orbitals. The green and orange spheres represent the sublattice sites A and B, respectively. The nearest-, next-nearest hopping are indicated by the solid and dashed lines with anisotropy. The $p_x$ and $p_y$ orbitals are also shown. (b) Frequency dependence of the response tensor $\text{Im}\zeta^{zxy}_{\text{inj}}$ in the absence of orbital order ($\phi = 0$). (c) Frequency dependence of the response tensor $\text{Re}\zeta^{zxx}_{\text{inj}}$ in the presence of orbital magnetic order ($\phi = 0.01$). The dashed line showed $\hbar \omega = 1.0$ eV which used in panel (d). (d) Phase factor $\phi$ dependence of the response tensor $\text{Re}\zeta^{zxx}_{\text{inj}}$ at $\hbar \omega = 1.0$ eV. The dashed line shows $\phi = 0.01$ which used in panel (c). (e) Phase factor $\phi$ dependence of the equilibrium magnetization $M^{z}_{\text{eq,AO}}$. The dashed line shows $\phi = 0.01$ which used in panel (c).
    }
    \label{fig: no order and orbital order}
\end{figure*}

\section{Result}\label{sec: result}

In this section, we present the four models corresponding to the setups introduced in the previous section and show the numerical results of the frequency dependence of the response tensor. For all the models, the chemical potential $\mu$ is set to realize the insulating state, which means no fermi surface contribution, and the temperature $T$ is set to be zero. We denote the lattice constant by $a$.
To compare the magnitudes of the spin and orbital contributions, we specify the units used for each contribution. The spin and atomic orbital magnetization contributions are naturally expressed in units of the Bohr magneton $\mu_B$, whereas the itinerant orbital magnetization contribution depends on the lattice length scale $a$ and the system's energy scale $t$. We take $a=3\,\text{\AA}$ and $t=1\,\mathrm{eV}$, giving $ea^2t/\hbar\simeq2.4\mu_B$, and use this conversion to express the itinerant orbital magnetization contribution in units of $\mu_B$ throughout the following analysis.
Further details of the models and the parameters used in the calculations are provided in the Appendix~\ref{sec:appendix model}.

\subsection{No magnetic order and orbital magnetic order}

First, we consider a two-dimensional honeycomb lattice with $p_x$ and $p_y$ orbitals to describe both a state without
magnetic order and a state with orbital magnetic order (Fig.~\ref{fig: no order and orbital order}(a)). The Hamiltonian is given by
\begin{align}
    H =& 
    H_{\text{hop}} + H_{\text{mass}} + H_{\text{SOC}},
    \\
    H_{\text{hop}} =& 
    -\sum_{\braket{ij}\alpha ll'}t_{ijll'}c^{\dagger}_{i\alpha l}c_{j\alpha l'}
    \n
    &-
    \sum_{\braket{\braket{ij}}\alpha ll'}t_{ijll'}^{\prime}e^{-i\nu_{ij}\phi}c^{\dagger}_{i\alpha l}c_{j\alpha l'},
    \\
    H_{\text{mass}} =& 
    \sum_{i\alpha l} \Delta_i c^{\dagger}_{i\alpha l}c_{i\alpha l},
    \\
    H_{\text{SOC}} =& 
    \frac{i\lambda_A}{2}
    \sum_{i\alpha}\sigma^z_{\alpha\alpha}
    \left(
        c^{\dagger}_{i \alpha p_y}c_{i \alpha p_x} - c^{\dagger}_{i \alpha p_x}c_{i \alpha p_y}
    \right) 
    \n
    +&i\lambda_R
    \sum_{\braket{ij}l\alpha\beta}
    c^{\dagger}_{i\alpha l}
    \left(
    \bm{d}_{ij} \times \bm{\sigma}
    \right)_{\alpha\beta}^{z}
    c_{j\beta l},
\end{align}
where $c^{\dagger}_{i\alpha l}$ and $c_{i\alpha l}$ are the creation and annihilation operators of an electron at site $i$ with spin $\alpha = \uparrow, \downarrow$ and orbital $l = p_x, p_y$, respectively. The hopping amplitudes $t_{ijll'}$ and $t_{ijll'}^{\prime}$ correspond to nearest- and next-nearest-neighbor sites, respectively, while $\braket{ij}$ and $\braket{\braket{ij}}$ denote sums over these bonds.
$\nu_{ij} = +1$ $(-1)$ 
for the hopping from site $i$ to $j$ in (anti-)clock-wise direction with respect to the center of the hexagon and $\phi$ is the phase factor of the next-nearest-neighbor hopping.
$\Delta_i$ is the staggered pontential, which takes the value $\Delta$ and $-\Delta$ for A and B sublattices, respectively.
The spin-orbit coupling consists of atomic and Rashba terms,
with coupling strengths $\lambda_A$ and $\lambda_R$,
respectively.
$\bm{d}_{ij} = \bm{x}_i - \bm{x}_j$ is the vector
pointing from site $j$ to site $i$. The hopping amplitude is determined using the Slater-Koster tables: $t_{ijp_x p_x} = \eta_{\sigma}\cos^2 \theta_{ij}$, $t_{ijp_y p_y} = \eta_{\sigma}\sin^2 \theta_{ij}$, $t_{ijp_x p_y} = t_{ijp_y p_x} = \eta_{\sigma}\cos \theta_{ij}\sin \theta_{ij}$. The next-nearest-neighbor hopping amplitudes $t'_{ij,ll'}$ have the same angular dependence. $\theta_{ij}$ is the angle between the bond connecting sites $i$ and $j$ and the $x$ axis. $\eta_{\sigma}$ is the parameter of the $\sigma$-type hopping. Here, we neglect the $\pi$-type hopping, which is expected to be smaller than the $\sigma$-type hopping. 
We introduce the imaginary hopping in the next-nearest-neighbor hopping term, which has the same form as the Haldane model~\cite{Haldane1988-by}. For $\phi=0$ and $\phi = \pi$, the system preserves time-reversal symmetry and exhibits no orbital magnetic order. In contrast, other values of $\phi$ break time-reversal symmetry and induces orbital magnetic order. 

\begin{figure*}[t]
    \centering
    \includegraphics[width = \linewidth]{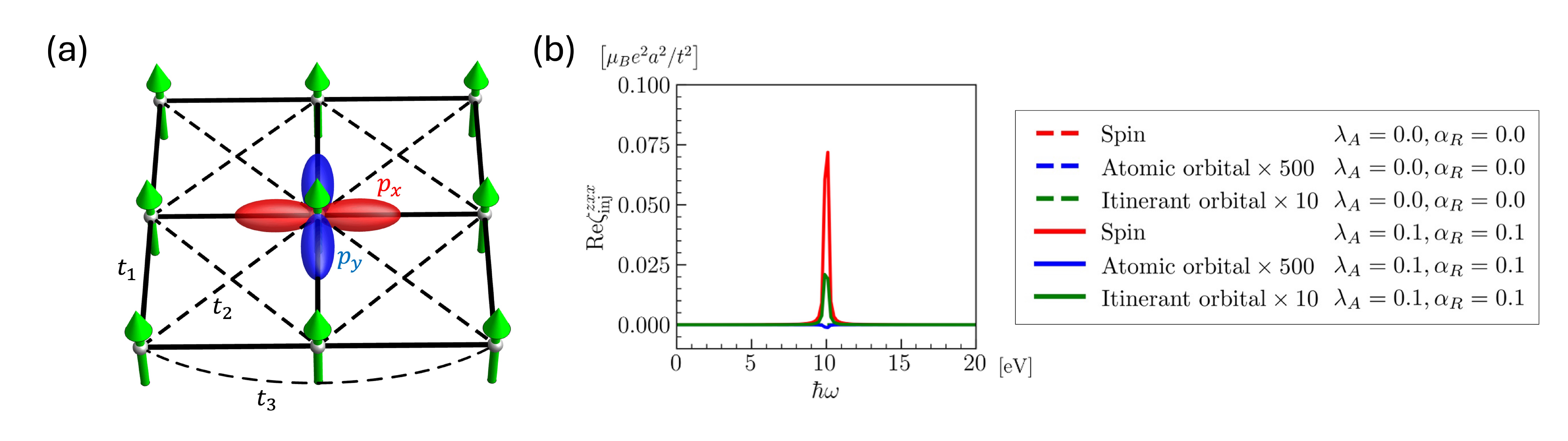}
    \caption{ 
        Schematic and numerical results for a collinear magnet. (a) Schematic illustration of a collinear ferromagnet on a square lattice. The green arrows indicate the spin moments, and the nearest-, next-nearest-, and third-nearest-neighbor hopping parameters $t_1$, $t_2$, and $t_3$, together with the $p_x$ and $p_y$ orbitals, are shown. (b) Frequency dependence of the response tensor $\text{Re}\zeta^{zxx}_{\text{inj}}$. The spin, atomic orbital, and itinerant orbital contributions are shown with and without spin-orbit coupling.
    }
    \label{fig: collinear}
\end{figure*}

Figure~\ref{fig: no order and orbital order}(b) shows the frequency dependence of the response tensor $\operatorname{Im}\zeta^{zxy}_{\mathrm{inj}}$ corresponding to the inverse Faraday effect in the absence of magnetic order. The spin, atomic orbital, and itinerant orbital contributions are shown both with and without SOC. 
As expected from the symmetry analysis in Sec.~\ref{sec: spin point group analysis}, the spin response vanishes without SOC, whereas both orbital contributions remain finite and the orbital contributions are larger than the spin contribution even with SOC. Furthermore, the atomic and itinerant orbital contributions are comparable in magnitude. This behavior is consistent with the previous study of the inverse Faraday effect in a multiorbital model using Floquet theory ~\cite{Tazuke2025-nk}.

Figure~\ref{fig: no order and orbital order}(c) shows the frequency dependence of the tensor $\operatorname{Re}\zeta^{zxx}_{\mathrm{inj}}$ corresponding to the inverse Cotton--Mouton effect in the presence of orbital magnetic order, with $\phi=0.01$. As in the case without magnetic order, the spin response vanishes in the absence of SOC, whereas the orbital response remains finite, consistent with the symmetry analysis in Sec.~\ref{sec: spin point group analysis}. The numerical results further show that the orbital contributions dominate over the spin contribution even if we set finite SOCs.
To examine how the response depends on orbital magnetic order, we plot its \(\phi\) dependence in Fig.~\ref{fig: no order and orbital order}(d)
at $\hbar\omega=1.0\,\mathrm{eV}$, near the resonant frequency in panel (c). The magnitude of the orbital response increases with $|\phi|$. At $|\phi|=0.1$, the response becomes comparable in magnitude to the inverse Faraday response in the absence of magnetic order shown in panel (b). This value of $\phi$ lies within the range of hopping phases associated with orbital magnetic order obtained in a theoretical study of a kagome lattice model~\cite{Zhou2022-jb}.

Figure~\ref{fig: no order and orbital order}(e) shows the $\phi$ dependence of the equilibrium magnetization before irradiation of light. The equilibrium spin, atomic orbital, and itinerant orbital magnetizations are evaluated at zero temperature using
\begin{align}
    M^{\mu}_{\mathrm{eq}} &= 
    M^{\mu}_{\mathrm{eq,S}}
    +
    M^{\mu}_{\mathrm{eq,AO}}
    +
    M^{\mu}_{\mathrm{eq,IO}}
    ,
    \\
    M^{\mu}_{\mathrm{eq,S}}
    &=
    -\frac{2\mu_B}{\hbar}
    \int_{\bm{k}}\sum_a
    \braket{u_{a\bm{k}}|S^\mu|u_{a\bm{k}}}
    f_{a\bm{k}},
    \\
    M^{\mu}_{\mathrm{eq,AO}}
    &=
    -\frac{\mu_B}{\hbar}
    \int_{\bm{k}}\sum_a
    \braket{u_{a\bm{k}}|L^\mu|u_{a\bm{k}}}
    f_{a\bm{k}},
    \\
    M^{\mu}_{\mathrm{eq,IO}}
    &=
    \frac{e}{2\hbar}
    \epsilon_{\mu\nu\lambda}
    \int_{\bm{k}}
    \sum_a
    f_{a\bm{k}}
    \n
    &\times
    \operatorname{Im}
    \braket{
        \partial_{\nu}u_{a\bm{k}}
        | 
        H_{\bm{k}}+\epsilon_{a\bm{k}}-2\mu
        | \partial_{\lambda}u_{a\bm{k}}
    }
    .
\end{align}
Comparing the light-induced and equilibrium magnetizations in Figs.~\ref{fig: no order and orbital order}(d) and (e), we estimate that a strength of the electric field of approximately $E=2.4\,\mathrm{MV/cm}$ is required for the induced orbital magnetization to become comparable to its equilibrium value. This estimate suggests that optical fields accessible in pulsed experiments could induce an orbital magnetization comparable to that associated with the preexisting orbital magnetic order, potentially enabling optical switching of magnetization.
We note that the estimated value of the electric field depends on the relaxation time $\tau$. The relaxation rate used in the present calculation corresponds to $\tau=13.2,\mathrm{fs}$. The required electric-field strength decreases with increasing relaxation time.

\begin{figure*}[t]
    \centering
    \includegraphics[width = \linewidth]{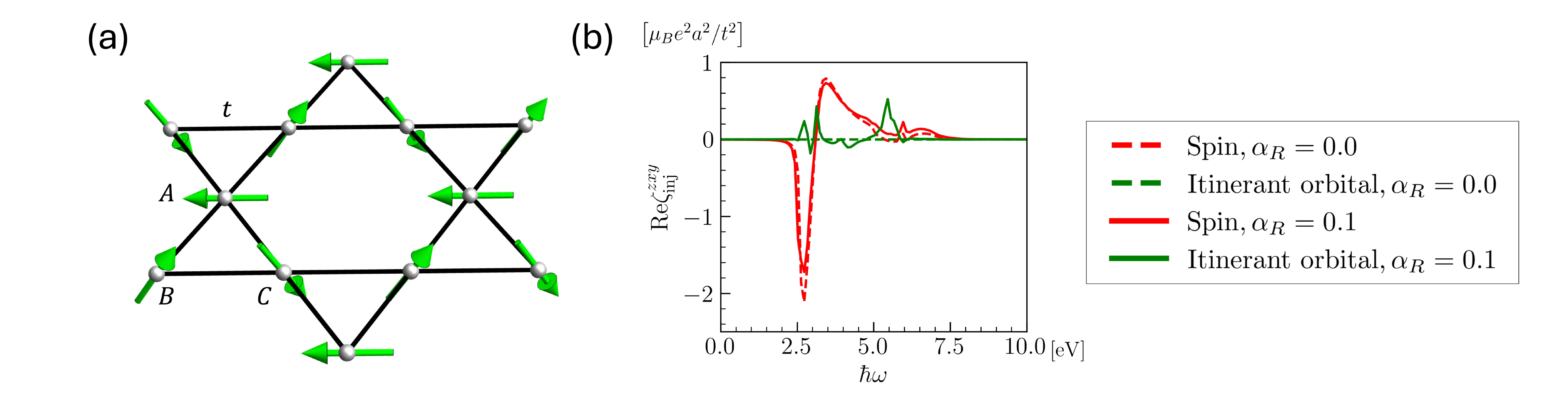}
    \caption{ 
        Schematic and numerical results for a coplanar magnet. (a) Schematic illustration of a coplanar magnet on a kagome lattice. The green arrows indicate the spin moments, while the nearest-neighbor hopping parameter, $t$, and the labels of the three sublattices, A, B, and C, are also shown. (b) Frequency dependence of the response tensor $\text{Re}\zeta^{zxy}_{\text{inj}}$. The spin and itinerant-orbital contributions are shown both with and without spin-orbit coupling.
    }
    \label{fig: coplanar}
\end{figure*}

\subsection{Collinear order}

Second, we consider a collinear ferromagnetic order on a two-dimensional square lattice with $p_x$ and $p_y$ orbitals (Figure~\ref{fig: collinear}(a)). The Hamiltonian reads
\begin{align}
    H =& 
    H_{\text{hop}} + H_{\text{mag}} + H_{\text{SOC}},
    \\
    H_{\text{hop}} =& 
    -\sum_{ij\alpha ll'}t_{ijll'}c^{\dagger}_{i\alpha l}c_{j\alpha l'},
    \\
    H_{\text{mag}} =& 
    -J\sum_{i\alpha l}\bm{S}_i \cdot c^{\dagger}_{i\alpha l}\bm{\sigma}_{\alpha\beta}c_{i\beta l},
    \\
    H_{\text{SOC}} =& 
    \frac{i\lambda_A}{2}
    \sum_{i\alpha}\sigma^z_{\alpha\alpha}
    \left(
        c^{\dagger}_{i \alpha p_y}c_{i \alpha p_x} - c^{\dagger}_{i \alpha p_x}c_{i \alpha p_y}
    \right) 
    \n
    +&i\lambda_R
    \sum_{\braket{ij}l\alpha\beta}
    c^{\dagger}_{i\alpha l}
    \left(
    \bm{d}_{ij} \times \bm{\sigma}
    \right)_{\alpha\beta}^{z}
    c_{j\beta l},
\end{align}
where $t_{ijll'}$ denotes the hopping amplitude. Hopping processes up to third order are taken into account, and, as in the honeycomb model, the hopping amplitudes are determined using the Slater-Koster tables.
$J$ is the exchange coupling between the conduction electrons and the localized spins and $\bm{S}_i$ is the localized spin at site $i$ which normalized to unity (i.e. $|\bm{S}_i| = 1$). In the present model, we consider a ferromagnetic order with $\bm{S}_i = (0,0,1)$ for all sites $i$.
The spin-orbit coupling term has the same form as the honeycomb model in the previous subsection. The hopping amplitudes $t_{ijll'}$ are determined using the Slater-Koster tables, as in the honeycomb model.

In the absence of SOC, this model belongs to the spin point group
$^{1}4/^{1}m^{1}m^{1}m$. This symmetry allows
$\operatorname{Re}\zeta^{zxx}_{\mathrm{inj}} = \operatorname{Re}\zeta^{zyy}_{\mathrm{inj}}, \operatorname{Re}\zeta^{zyy}_{\mathrm{inj}}$ for the spin response and forbids all the components of the orbital response.
With SOC, the symmetry is reduced to the magnetic point group
$4m'm'$, under which these components are allowed for both spin and orbital responses.
We focus on $\operatorname{Re}\zeta^{zxx}_{\mathrm{inj}}$ in the following analysis.

Figure~\ref{fig: collinear}(b) shows the frequency dependence of the response tensor $\operatorname{Re}\zeta^{zxx}_{\mathrm{inj}}$ corresponding to the inverse Cotton-Mouton effect in the collinear ferromagnet. Both the spin and orbital responses vanish in the absence of SOC, consistent with the symmetry constraints in Sec.~\ref{sec: spin point group analysis}. 
In the presence of SOC, all contributions become nonzero and depend on the SOC strength, with the spin contribution dominating. However, the spin response is substantially small since it requires SOC to be finite. Indeed, the spin response is one to three orders of magnitude smaller than the dominant orbital responses shown in Fig.~\ref{fig: no order and orbital order}. These results indicate that the response in collinear magnets is suppressed in the weak-SOC regime compared with the other setups considered here.

\begin{figure*}[t]
    \centering
    \includegraphics[width = \linewidth]{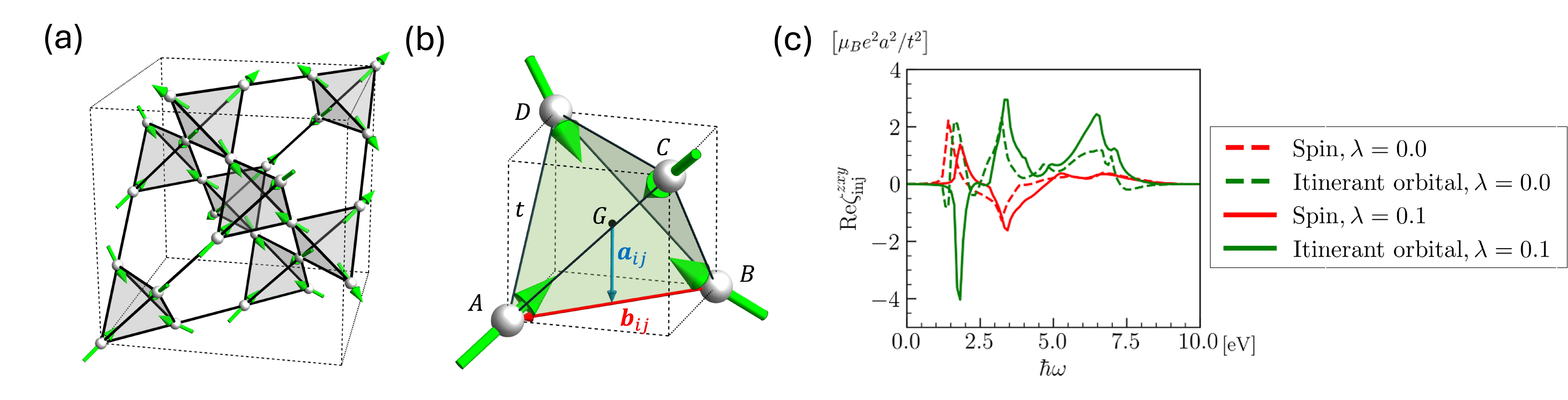}
    \caption{ 
        Schematic and numerical results for a noncoplanar magnet. (a) Schematic illustration of a noncoplanar magnet on a pyrochlore lattice with an all-in-all-out magnetic structure. The green arrows indicate the spin moments, and the nearest-neighbor hopping parameter $t$ is also shown. (b) Enlarged view of the unit cell, showing the nearest-neighbor hopping parameter $t$ and the sublattice labels A, B, C, and D. $G$ denotes the center of the tetrahedron formed by the four sites. The vectors $\bm{a}_{ij}$ and $\bm{b}_{ij}$, which determine the vector $\bm{g}_{ij}$ in the spin-orbit coupling, are also shown. (c) Frequency dependence of the response tensor $\text{Re}\zeta^{zxy}_{\text{inj}}$. The spin and itinerant-orbital contributions are shown both with and without spin-orbit coupling.
    }
    \label{fig: noncoplanar}
\end{figure*}

\subsection{Coplanar order}

Third, we consider a coplanar magnetic order on a two-dimensional kagome lattice with $s$ orbitals (Figure~\ref{fig: coplanar}(a)). The Hamiltonian has the form
\begin{align}
    H =& 
    H_{\text{hop}} + H_{\text{mag}} + H_{\text{SOC}},
    \\
    H_{\text{hop}} =& 
    -t\sum_{\braket{ij}\alpha}c^{\dagger}_{i\alpha}c_{j\alpha},
    \\
    H_{\text{mag}} =& 
    -J\sum_{i\alpha l}\bm{S}_i \cdot c^{\dagger}_{i\alpha l}\bm{\sigma}_{\alpha\beta}c_{i\beta l},
    \\
    H_{\text{SOC}} =& 
    i\lambda_R
    \sum_{\braket{ij}l\alpha\sigma'}
    c^{\dagger}_{i\sigma l}
    \left(
    \bm{d}_{ij} \times \bm{\sigma}
    \right)_{\alpha\beta}^{z}
    c_{j\beta l},
\end{align}
where $t$ is the nearest-neighbor hopping amplitude. In this model, we consider a coplanar magnetic order with a $120^{\circ}$ structure. The localized spins are given by 
$\bm{S}_A = (-1,0,0), \bm{S}_B = (1/2, 0, \sqrt{3}/2), \bm{S}_C = (1/2, 0, -\sqrt{3}/2)$, which lies in the $xz$ plane. The Rashba spin-orbit coupling is introduced as in the previous models.

In the absence of SOC, this model belongs to the spin point group
$^{3_{001}}6/^{1}m^{2_{100}}m^{2_{110}}m$, which allows
$\operatorname{Re}\zeta^{xxx}_{\mathrm{inj}} = -\operatorname{Re}\zeta^{xyy}_{\mathrm{inj}} = \operatorname{Re}\zeta^{zxy}_{\mathrm{inj}} = \operatorname{Re}\zeta^{zyx}_{\mathrm{inj}}$ for the spin response and forbids all the components of the orbital response.
With SOC, the symmetry is reduced to the magnetic point group
$m$, under which these components are allowed for both spin and orbital responses.
We focus on $\operatorname{Re}\zeta^{zxy}_{\mathrm{inj}}$ in the following analysis.

Figure~\ref{fig: coplanar}(b) shows the frequency dependence of the response tensor $\operatorname{Re}\zeta^{zxy}_{\mathrm{inj}}$ corresponding to the inverse Cotton-Mouton effect in the coplanar magnet. Since the model includes only $s$ orbitals, the atomic orbital contribution vanishes, while an itinerant orbital contribution can be finite. Consistent with the symmetry analysis in Sec.~\ref{sec: spin point group analysis}, the spin response remains finite in the absence of SOC, whereas the itinerant orbital response vanishes. 
While the orbital response is dominant in the no magnetic order and orbital magnetic order (Fig.~\ref{fig: no order and orbital order}), the spin response has a dominant contribution in the coplanar magnet (Fig.~\ref{fig: coplanar}) and its magnitude is about ten times larger than that in the collinear magnet (Fig.~\ref{fig: collinear}). This demonstrates that the coplanar magnetic order provides a route to a large light-induced magnetization dominated by the spin contribution.

\subsection{Noncoplanar order}

Finally, we consider a noncoplanar magnetic order on a 3D pyrochlore lattice with $s$ orbitals (Figure~\ref{fig: noncoplanar}(a,b)). The Hamiltonian is written as
\begin{align}
    H =& 
    H_{\text{hop}} + H_{\text{mag}} + H_{\text{SOC}},
    \\
    H_{\text{hop}} =& 
    -t\sum_{\braket{ij}\alpha}c^{\dagger}_{i\alpha}c_{j\alpha},
    \\
    H_{\text{mag}} =& 
    -J\sum_{i\alpha l}\bm{S}_i \cdot c^{\dagger}_{i\alpha l}\bm{\sigma}_{\alpha\beta}c_{i\beta l},
    \\
    H_{\text{SOC}} =&
    -i\lambda\sum_{\braket{ij}\alpha\beta}
    c^{\dagger}_{i\alpha}
    \left(
        \bm{g}_{ij} \cdot \bm{\sigma}
    \right)_{\alpha\beta}
    c_{j\beta}.
\end{align}
We consider a noncoplanar magnetic order with an all-in-all-out structure, where the localized spins are given by
$\bm{S}_A = (1,1,1)/\sqrt{3}, \bm{S}_B = (-1,-1,1)/\sqrt{3}, \bm{S}_C = (-1,1,-1)/\sqrt{3}, \bm{S}_D = (1,-1,-1)/\sqrt{3}$ for the four sublattices forming a tetrahedron.
$\lambda$ is the strength of the spin-orbit coupling and
the vector $\bm{g}_{ij}$ is given by 
$\bm{g}_{ij} = \bm{a}_{ij} \times \bm{b}_{ij} / |\bm{a}_{ij} \times \bm{b}_{ij}|$, where 
$\bm{a}_{ij} = (\bm{x}_i + \bm{x}_j)/2 - \bm{x}_G$ and
$\bm{b}_{ij} = \bm{x}_i -\bm{x}_j$
with $\bm{x}_G = (\bm{x}_A + \bm{x}_B + \bm{x}_C + \bm{x}_D)/4$ being the center of the tetrahedron.

In the absence of SOC, this model belongs to the spin point group
$^{2_{001}}m^{3_{111}}\bar{3}^{m_{110}}m$. This symmetry allows
$\operatorname{Re}\zeta^{xyz}_{\mathrm{inj}} = \operatorname{Re}\zeta^{xzy}_{\mathrm{inj}} = \operatorname{Re}\zeta^{yzx}_{\mathrm{inj}} = \operatorname{Re}\zeta^{yxz}_{\mathrm{inj}} = \operatorname{Re}\zeta^{zxy}_{\mathrm{inj}} = \operatorname{Re}\zeta^{zyx}_{\mathrm{inj}}$ for not only spin but also orbital responses.
With SOC, the symmetry is reduced to the magnetic point group
$m\bar{3}m'$, under which these components are also allowed for both spin and orbital responses.
We focus on $\operatorname{Re}\zeta^{zxy}_{\mathrm{inj}}$ in the following analysis.

Figure~\ref{fig: noncoplanar}(c) shows the frequency dependence of the response tensor $\operatorname{Re}\zeta^{zxy}_{\mathrm{inj}}$ corresponding to the inverse Cotton-Mouton effect in the noncoplanar magnet. As in the coplanar model, there is no atomic orbital contribution, but there is a finite itinerant orbital contribution. Consistent with the symmetry analysis in Sec.~\ref{sec: spin point group analysis}, both the spin and orbital responses remain finite in the absence of SOC. Remarkably, the two contributions have comparable magnitudes, a quantitavie finding that cannot be inferred from the symmetry analysis alone. This contrasts with the other setups in Figs.~\ref{fig: no order and orbital order}, \ref{fig: collinear}, and \ref{fig: coplanar}, where one dominates over the other. Both contributions are also comparable to the spin response in the coplanar magnet. 
Among the spin magnetic orders, the noncoplanar magnet is the only setup in which the orbital response arises without SOC.
We may attribute the orbital magnetization response without SOC to the effective magnetic flux associated with the scalar spin chirality of the noncoplanar spin configuration, which influences the orbital motion of electrons in a manner analogous to the mechanism underlying the topological Hall effect.

\section{Discussion}\label{sec: discussion and summary}

\begin{table*}[t]
    \caption{
        Dominant contributions to light-induced magnetization in each magnetic order considered. 
        For each setup, we indicate whether
    the spin or orbital contribution dominates and whether
    SOC is required for the dominant response.
    }
    \begin{tabular}{c|c|c}
        \hline
        Order & Dominant response & SOC dependence \\
        \hhline{=|=|=}
        No magnetic order & Orbital & Without SOC \\
        Orbital magnetic order & Orbital & Without SOC \\
        Spin magnetic order (collinear) & Spin & With SOC \\
        Spin magnetic order (coplanar) & Spin & Without SOC \\
        Spin magnetic order (noncoplanar) & Comparable & Without SOC \\
        \hline
    \end{tabular}
    \label{tab:summary of results}
\end{table*}

We have investigated the influence of magnetic order on the inverse Faraday and inverse Cotton–Mouton effects, focusing on the relative magnitudes of the spin and orbital responses and the role of spin–orbit coupling. In this section, we summarize our results and discuss their implications. We also identify candidate materials for experimental observation and provide a brief conclusion of this paper.

Table~\ref{tab:summary of results} summarizes the results for each setup. Both in the absence of magnetic order and in the presence of orbital magnetic order, the orbital contribution dominates over the spin contribution, and remains finite without SOC. In contrast, the spin contribution dominates in collinear and coplanar magnets. These two cases differ in their SOC dependence: the spin response requires SOC in the collinear magnet but remains finite without SOC in the coplanar magnet. In noncoplanar magnets, the spin and orbital contributions have comparable magnitudes, and both remain finite without SOC.

For systems with orbital magnetic order, our calculations show that the orbital contribution to the inverse Cotton–Mouton effect increases with the strength of the orbital magnetic order and can become comparable in magnitude to the inverse Faraday effect in the absence of magnetic order. This dependence suggests that the inverse Cotton–Mouton effect can provide an optical probe of equilibrium orbital magnetic order. Beyond probing the equilibrium state, our estimates indicate that experimentally accessible optical fields can induce an orbital magnetization comparable to the preexisting equilibrium magnetization. This suggests that light can substantially modify the orbital magnetization, and the inverse Cotton–Mouton effect provides a good probe of orbital magnetization.

Among spin-ordered systems, both the spin and orbital responses considered here vanish in collinear magnets without SOC. In coplanar magnets, the spin response can arise without SOC, whereas the orbital response remains forbidden. Noncoplanar magnets, in contrast, can support both spin and orbital responses without SOC, and our calculations show that the two contributions can have comparable magnitudes.
These results suggest that engineering the magnetic structure offers a route to enhancing both spin and orbital magnetization responses without relying on strong SOC.

Let us briefly comment on the shift component of the response which we did not analyze in our model calculations. Although the injection component dominates in the clean limit considered here, the shift component can also contribute under experimental conditions. In the photovoltaic effect under linearly (circularly) polarized light, time-reversal symmetry forbids the injection (shift) current while allowing the shift (injection) current, whereas the combined symmetry of spatial inversion and time reversal (\(PT\) symmetry) gives the opposite selection rule~\cite{Ahn2020-vo,Watanabe2021-ut}. 
For the magnetization response, time-reversal symmetry forbids the shift contribution to the inverse Faraday effect in systems without magnetic order. However, because magnetization is invariant under inversion, \(PT\) symmetry provides no complementary selection rule and magnetically ordered systems can generally exhibit both shift and injection responses. Nevertheless, additional symmetries can selectively forbid the shift contribution for specific tensor components: for example, \(m_xT\) symmetry forbids \(\operatorname{Re}\zeta^{zxy}_{\mathrm{shift}}\) while allowing \(\operatorname{Re}\zeta^{zxy}_{\mathrm{inj}}\). Such symmetries allow us to probe the response arising purely from magnetic order.

We now discuss several candidate materials for experimental observation. For orbital magnetic order, the graphene heterostructures, including twisted bilayer graphene~\cite{Tschirhart2021-yn,Grover2022-py} and rhombohedral graphene~\cite{Han2023-fs}, as well as the kagome compounds AV$_3$Sb$_5$ (A = K, Rb, Cs)~\cite{Jiang2021-kb,Mielke2022-sn} are promising platforms for probing the orbital magnetic order through the inverse Cotton-Mouton effect. For spin magnetic order, Mn$_3$Z (Z = Sn, Ge)~\cite{Nakatsuji2015-id,Kiyohara2016-ly,Nayak2016-ad}, which hosts nearly coplanar 120$^{\circ}$ spin structures on kagome layers, offers a platform for exploring a predomiantly spin response. Pyrochlore iridates $R_2$Ir$_2$O$_7$ ($R$ = rare earth) with all-in-all-out spin structures~\cite{Tomiyasu2012-hq,Sagayama2013-bv,Donnerer2016-vo,Guo2016-mk} are candidates for investigating sizable spin and orbital responses and exploring their potential for efficient optical contrtol of magnetism. Another candidate exhibiting all-in–all-out magnetic order on the pyrochlore lattice is FeF$_3$~\cite{De-Pape1986-yf,Reimers1991-sm,Sadeghi2015-xj}, which has weaker SOC than iridates, and it is interesting for examing nonrelativistic contributions to light-induced magnetization.

In conclusion, our results highlight the importance of orbital contributions to light-induced magnetization, including in magnetically ordered systems. Remarkably, in three of the four setups exhibiting sizable responses without SOC, the orbital contribution either dominates over or is comparable to the spin contribution.
Our analysis identifies several settings in which orbital responses become particularly important: systems with gapless dispersions, where scaling analysis predicts a stronger low-frequency divergence of the itinerant orbital response; systems with orbital magnetic order, which directly modifies the orbital electronic structure; and noncoplanar magnets, where the effective magnetic flux associated with scalar spin chirality influences the orbital motion of electrons.
These findings demonstrate that orbital degrees of freedom are essential for understanding both the magnitude and the physical mechanisms of light-induced magnetization. They also suggest that magnetic order is a key ingredient in designing large orbital responses without relying on strong SOC. We hope that our findings stimulate further theoretical and experimental efforts to exploit orbital degrees of freedom for optical control of magnetization.

\acknowledgments

We thank H. Watanabe, J. $\bar{\mathrm{O}}$ik\'{e}, H. Yoshida, J. Matsuda, and A. Kajihara for fruitful discussions.
This work was supported by JSPS KAKENHI, Grants No. 24H02231, 23K25816, 23K17665, 24K00568, JST SPRING JPMJFR257C, JST CREST JPMJCR26R2 (T.M.).
K.T. was supported by JST SPRING, Grant Number JPMJSP2108 and the Forefront Physics and Mathematics program to drive transformation (FoPM).
K.S. acknowledges financial support from the RIKEN Special Postdoctoral Researcher (SPDR) Program.

The authors used ChatGPT (GPT-6 series) to assist with language editing and code development. The authors critically reviewed the content and take full responsibility for this work.

\begin{widetext}

\appendix

\section{Details of the model}\label{sec:appendix model}

In this appendix, we present the details of the Hamiltonian in momentum space and the parameters for each model.
The Hamiltonian in momentum space is represented as 
\begin{align}
    H &= \sum_{\bm{k}}
    \bm{c}^{\dagger}_{\bm{k}} H_{\bm{k}} \bm{c}_{\bm{k}}.
\end{align}

\subsection{No order and orbital order}

The basis of the Hamiltonian is given by 
\begin{align}
    \bm{c}_{\bm{k}}
    &=
    \left(
        c_{\bm{k},A,p_x,\uparrow},
        c_{\bm{k},A,p_x,\downarrow},
        c_{\bm{k},A,p_y,\uparrow},
        c_{\bm{k},A,p_y,\downarrow},
        c_{\bm{k},B,p_x,\uparrow},
        c_{\bm{k},B,p_x,\downarrow},
        c_{\bm{k},B,p_y,\uparrow},
        c_{\bm{k},B,p_y,\downarrow}
    \right)^{\mathsf T}.
\end{align}

With this basis, the Bloch Hamiltonian is represented as the sum of the hopping, mass, and spin-orbit coupling (SOC) terms:
\begin{align}
    H_{\bm{k}} &= H^{\text{hop}}_{\bm{k}} + H^{\text{mass}}_{\bm{k}} + H^{\text{SOC}}_{\bm{k}},
\end{align}

The hopping term is given by
\begin{align}
    H_{\bm{k}}
    &=
    \begin{pmatrix}
        F_{+} & G^{\dagger} \\
        G & F_{-}
    \end{pmatrix},
\end{align}
where $F_{\pm}$ and $G$ are given by
\begin{align}
    F_{\eta}
    &= 
    \begin{pmatrix}
        f_{11}^{\eta} & f_{12}^{\eta} \\
        f_{21}^{\eta} & f_{22}^{\eta}
    \end{pmatrix}
    \otimes 
    \sigma_0,
    \quad
    G
    =
    \begin{pmatrix}
        g_{11} & g_{12} \\
        g_{21} & g_{22}
    \end{pmatrix}
    \otimes
    \sigma_0.
\end{align}
Here, $\eta = \pm 1$ and $\sigma_0$ is Pauli matrix representing the spin degree of freedom. The matrix elements $f_{ij}^{\eta}$ and $g_{ij}$ are given by
\begin{align}
    f_{11}^{\eta}
    &=
    -2t_2\sum_{j=1}^{3}
    \cos^2(\theta_j-\pi/2)\,
    \cos(\bm{k}\cdot\bm{b}_j+\eta\phi),
    \\
    f_{12}^{\eta} &= f_{21}^{\eta}
    =
    -2t_2\sum_{j=1}^{3}
    \cos(\theta_j-\pi/2)\sin(\theta_j-\pi/2)\,
    \cos(\bm{k}\cdot\bm{b}_j+\eta\phi),
    \\
    f_{22}^{\eta}
    &=
    -2t_2\sum_{j=1}^{3}
    \sin^2(\theta_j-\pi/2)\,
    \cos(\bm{k}\cdot\bm{b}_j+\eta\phi),
    \\
    g_{11}
    &=
    -t_1\sum_{j=1}^{3}
    \cos^2\theta_j\,
    e^{-i\bm{k}\cdot\bm{\delta}_j},
    \
    g_{12} = g_{21}
    =
    -t_1\sum_{j=1}^{3}
    \cos\theta_j\sin\theta_j\,
    e^{-i\bm{k}\cdot\bm{\delta}_j},
    \
    g_{22}
    =
    -t_1\sum_{j=1}^{3}
    \sin^2\theta_j\,
    e^{-i\bm{k}\cdot\bm{\delta}_j},
\end{align}
where $\theta_j$ and vectors $\bm{\delta}_j$ and $\bm{b}_j$ are defined as
\begin{align}
    \theta_1 &= \frac{\pi}{2},\
    \theta_2 = \frac{7\pi}{6},\
    \theta_3 = \frac{11\pi}{6},\
    \bm{\delta}_1 = a(0,1),\
    \bm{\delta}_2 = a\left(-\frac{\sqrt{3}}{2},-\frac{1}{2}\right),\
    \bm{\delta}_3 = a\left(\frac{\sqrt{3}}{2},-\frac{1}{2}\right),\\
    \bm{b}_1 &= \sqrt{3}a(1,0),\
    \bm{b}_2 = \sqrt{3}a\left(-\frac{1}{2},\frac{\sqrt{3}}{2}\right),\
    \bm{b}_3 = \sqrt{3}a\left(-\frac{1}{2},-\frac{\sqrt{3}}{2}\right).
\end{align}

The mass term and the SOC term are given by
\begin{align}
    H^{\text{mass}}_{\bm{k}} &=
    \Delta \rho_z \otimes \tau_0 \otimes \sigma_0,
    \\
    H^{\text{SOC}}_{\bm{k}} &= 
    \frac{\lambda_A}{2}\rho_0 \otimes \tau_y \otimes \sigma_z
    +
    \lambda_R \rho_x \otimes \tau_0 \otimes 
    \sum_{j=1}^{3}
    \left(
        \bm{\delta}_j \times \bm{\sigma}
    \right)^z
    \sin(\bm{k}\cdot\bm{\delta}_j)
    +
    \lambda_R \rho_y \otimes \tau_0 \otimes 
    \sum_{j=1}^{3}
    \left(
        \bm{\delta}_j \times \bm{\sigma}
    \right)^z
    \cos(\bm{k}\cdot\bm{\delta}_j)
    ,
\end{align}
where $\rho_i$ and $\tau_i$ are Pauli matrices representing the sublattice and orbital degree of freedom.

In this model, the spin and atomic orbital angular momentum operators are given by
\begin{align}
    S^{\mu} &= \frac{\hbar}{2} \rho_0 \otimes \tau_0 \otimes \sigma_{\mu},\\
    L^{z} &= \hbar \rho_0 \otimes \tau_y \otimes \sigma_z.
\end{align}
We note that only the $z$ component of the orbital angular momentum operator is defined since the model includes only $p_x$ and $p_y$ orbitals.

We used the parameters $t_1 = 1.0, t_2 = 0.2, \Delta = 0.5, \mu = 0.3, \tau = 20$ for the numerical calculation.

\subsection{Collinear order}

The basis of the Hamiltonian is given by
\begin{align}
    \bm{c}_{\bm{k}}
    &=
    \left(
        c_{\bm{k},p_x,\uparrow},
        c_{\bm{k},p_x,\downarrow},
        c_{\bm{k},p_y,\uparrow},
        c_{\bm{k},p_y,\downarrow}
    \right)^{\mathsf T}.
\end{align}

With this basis, the Bloch Hamiltonian is repsented as the sum of the hopping term, the SOC term, and the magnetic term:
\begin{align}
    H_{\bm{k}}
    &=
    H_{\bm{k}}^{\text{hop}} + H_{\bm{k}}^{\text{SOC}} + H_{\bm{k}}^{\text{mag}}.
\end{align}

The hopping term is given by
\begin{align}
    H_{\bm{k}}^{\text{hop}}
    &=
    \begin{pmatrix}
        -2t_1\cos k_x - 2t_2 \cos k_x \cos k_y - 2t_3 \cos 2k_x & 2t_2 \sin k_x \sin k_y \\
        2t_2 \sin k_x \sin k_y & -2t_1\cos k_y - 2t_2 \cos k_x \cos k_y - 2t_3 \cos 2k_y
    \end{pmatrix}
    \otimes \sigma_0.
\end{align}

The SOC term and the magnetic term is given by
\begin{align}
    H_{\bm{k}}^{\text{SOC}}
    &=
    \frac{\lambda_A}{2}
    \tau_y \otimes \sigma_z
    +
    \lambda_R
    \tau_0 \otimes
    \left(
        \sin k_y \sigma_x - \sin k_x \sigma_y
    \right),
    \\
    H_{\bm{k}}^{\text{mag}}
    &=
    -J \tau_0 \otimes \sigma_z.
\end{align}

In this model, the spin and atomic orbital angular momentum operators are given by
\begin{align}
    S^{\mu} &= \frac{\hbar}{2} \tau_0 \otimes \sigma_{\mu},\\
    L^{z} &= \hbar \tau_y \otimes \sigma_z.
\end{align}
We note that only the $z$ component of the orbital angular momentum operator is defined since the model includes only $p_x$ and $p_y$ orbitals.

 We used the parameters $t_1 = 1.0, t_2 = 0.5, t_3 = 0.3, J = 5.0, \mu = -0.6, \tau = 20$ for the numerical calculation.

\subsection{Coplanar order}

The basis of the Hamiltonian is given by
\begin{align}
    \bm{c}_{\bm{k}}
    &=
    \left(
        c_{\bm{k},A,\uparrow},
        c_{\bm{k},A,\downarrow},
        c_{\bm{k},B,\uparrow},
        c_{\bm{k},B,\downarrow},
        c_{\bm{k},C,\uparrow},
        c_{\bm{k},C,\downarrow}
    \right)^{\mathsf T}.
\end{align}
With this basis, the Bloch Hamiltonian is represented as the sum of the hopping term, the SOC term, and the magnetic term:
\begin{align}
    H_{\bm{k}}
    &=
    H_{\bm{k}}^{\text{hop}} + H_{\bm{k}}^{\text{SOC}} + H_{\bm{k}}^{\text{mag}}.
\end{align}

The block matrices of the hopping term and the SOC term are given by
\begin{align}
    [H_{\bm{k}}^{\text{hop}}]_{\mu\nu}
    &= 
    -2t(1-\delta_{\mu\nu}) 
    \cos(\bm{k}\cdot \bm{b}_{\mu\nu})
    \sigma_0
    ,
    \\
    [H_{\bm{k}}^{\text{SOC}}]_{\mu\nu}
    &= 
    2i\lambda_R 
    \left(\bm{b}_{\mu\nu}\times \bm{\sigma}\right)^z
    \cos(\bm{k}\cdot \bm{b}_{\mu\nu}),
\end{align}
where $\mu,\nu$ denote the sublattice indices and $\sigma_{\mu}$ denotes the Pauli matrices for the spin degrees of freedom.
The magnetic part is given by
\begin{align}
    H_{\bm{k}}^{\text{mag}}
    &= -J
    \left[
        \text{diag}\left(-1,\frac{1}{2},\frac{1}{2}\right)\sigma^x
        +
        \text{diag}\left(0,\frac{\sqrt{3}}{2},-\frac{\sqrt{3}}{2}\right)\sigma^z
    \right].
\end{align}

In this model, the spin angular momentum operator is given by
\begin{align}
    S^{\mu} &= \frac{\hbar}{2} \rho_0 \otimes \sigma_{\mu}.
\end{align}

We used the parameters $t = 1.0, J = 2.0, \mu = 0.2, \tau = 20$ for the numerical calculation.

\subsection{Noncoplanar order}

The basis of the Hamiltonian is given by
\begin{align}
    \bm{c}_{\bm{k}}
    &=
    \left(
        c_{\bm{k},A,\uparrow},
        c_{\bm{k},A,\downarrow},
        c_{\bm{k},B,\uparrow},
        c_{\bm{k},B,\downarrow},
        c_{\bm{k},C,\uparrow},
        c_{\bm{k},C,\downarrow},
        c_{\bm{k},D,\uparrow},
        c_{\bm{k},D,\downarrow}
    \right)^{\mathsf T}.
\end{align}
With this basis, the Bloch Hamiltonian is represented as the sum of the hopping term, the SOC term, and the magnetic term:
\begin{align}
    H_{\bm{k}}
    &=
    H_{\bm{k}}^{\text{hop}} + H_{\bm{k}}^{\text{SOC}} + H_{\bm{k}}^{\text{mag}}.
\end{align}

The block matrices of the hopping term and the SOC term are given by
\begin{align}
    [H_{\bm{k}}^{\text{hop}}]_{\mu\nu}
    &= 
    -2t(1-\delta_{\mu\nu}) 
    \cos(\bm{k}\cdot \bm{b}_{\mu\nu}),
    \\
    [H_{\bm{k}}^{\text{SOC}}]_{\mu\nu}
    &=
    -2i\lambda 
    \bm{g}_{\mu\nu}\cdot \bm{\sigma},
\end{align}
where $\mu,\nu$ denote the sublattice indices.
The magnetic part  is given by
\begin{align}
    H_{\bm{k}}^{\text{mag}}
    &= -\frac{J}{\sqrt{3}}
    \left[
        \text{diag}(1,-1,-1,1)\sigma^x
        +
        \text{diag}(1,-1,1,-1)\sigma^y
        +
        \text{diag}(1,1,-1,-1)\sigma^z
    \right].
\end{align}

In this model, the spin angular momentum operator is given by
\begin{align}
    S^{\mu} &= \frac{\hbar}{2} I_{4} \otimes \sigma_{\mu},
\end{align}
where $I_{4}$ is the $4\times 4$ identity matrix for the sublattice degree of freedom.

We used the parameters $t = 1.0, J = \sqrt{3}, \mu = 0.8, \tau = 20$ for the numerical calculation.

\end{widetext}

\bibliography{main.bib}

\end{document}